%% file: main.tex
\documentclass[12pt, a4paper]{article}
\usepackage[utf8]{inputenc} 
\usepackage{amsmath, amssymb, amsfonts,amsthm}
\usepackage{graphicx, float, subcaption, tikz,array}
\usepackage{enumerate}
\usepackage{bm}
\usepackage{multirow}
\usepackage{booktabs} 
\usepackage[margin = 1in]{geometry}
\usepackage{authblk}
\usepackage{times}   
\usepackage{makecell}
\usepackage{diagbox}
\usepackage{tabularx}
\usepackage{hyperref}
\graphicspath{{images/}}
\hypersetup{
  colorlinks=true,
  allcolors=blue
}

\usepackage[english]{babel}

\title{Exploring Statistical Interaction Between Risk Factors for Complex Diseases Using an Index That Encompasses Additivity and Multiplicativity}

\author[1]{Zeluan Li}
\author[2]{Zewei Xiong}
\author[1]{Thuan Quoc Thach}
\author[3,4]{Evangelos Vassos}
\author[1]{Wing Chung Chang}
\author[1,*]{Pak Chung Sham}

\affil[1]{Department of Psychiatry, LKS Faculty of Medicine, The University of Hong Kong, Hong Kong, China}
\affil[2]{Department of Mathematics, Faculty of Science, Hong Kong Baptist University, Hong Kong, China}
\affil[3]{Social, Genetic and Developmental Psychiatry Centre, Institute of Psychiatry, Psychology and Neuroscience, King's College London, London, United Kingdom}
\affil[4]{National Institute for Health and Care Research Biomedical Research Centre: Maudsley, South London and Maudsley NHS Foundation Trust, London, United Kingdom}
\affil[*]{Corresponding author email: \texttt{pcsham@hku.hk}}

\date{}

\begin{document}

\maketitle

\begin{abstract}
The assessment of the interaction between risk factors on disease risk is highly scale-dependent, which can lead to conflicting or misleading conclusions. There is a strong need to develop a unified and feasible approach to facilitate statistical interaction assessment and interpretation.

Here, we propose an interaction measure, the Interaction Index \((I_I)\), derived by rescaling the excess relative risk due to interaction \((RERI)\). This index measures the interaction between two binary risk factors on a unified continuous disease risk scale that encompasses both additive and multiplicative effects. We explored the theoretical behaviour of \(I_I\) under a liability-threshold model and diverse etiological settings, then conducted simulation studies to assess the statistical performance of the raw estimator \(\widehat{I_I}\) and to evaluate different methods for bias correction and variance estimation. Variance estimation was also evaluated for two bias-corrected forms of \(\widehat{I_I}\).

We found the theoretical behaviour of \(I_I\) to depend on the residual distribution, disease frequency, effect sizes of risk factors, and causal pathway structures. Simulation results showed that \(\widehat{I_I}\) became less stable and more biased under highly imbalanced case-control designs. The jackknife method with Efron's correction achieved higher precision than other methods for variance estimation. Both the jackknife and second-order delta methods reduced the bias in \(\widehat{I_I}\), and variance estimation remained feasible for the resulting bias-corrected estimators. Finally, we established a practical stability criterion to ensure the reliable application of the Interaction Index.

In conclusion, the proposed Interaction Index provides a rigorous and convenient measure to assess the interaction in complex disease epidemiology. Our results support the feasibility of bias and variance estimation for this index and its application in practice. We have developed an R package \textit{InteractIndex} to facilitate the use of this index.
\end{abstract}


\section*{Introduction}

Statistical interaction between two risk factors occurs when their joint effect on an outcome deviates from the sum of their individual effects on a given scale\textsuperscript{1,2}. The characterization of interactions is important in Epidemiology and Public Health, because the effect of an additional risk factor may vary according to an individual's existing risk factor profile\textsuperscript{3}. However, the analysis and interpretation of interaction studies are complicated by the common use of 2 different measures of effects on risk: additively as excess risk (or risk difference) or multiplicatively as relative risk (or risk ratio). The adoption of these 2 different measures, and their corresponding statistical methodologies, by different researchers has led to conflicting claims and controversies in Epidemiology since the late 1970s. A classic example of this arose in the study of vulnerability and life events in depression, where an initial report of an interaction was challenged after re-analysis of the data by a different group\textsuperscript{4--6}. The first aim of this study is to propose a single statistical index for measuring interaction which encompasses additivity and multiplicativity on a single scale. Our index is a modification of the Relative Excess Risk due to Interaction (RERI), proposed by Rothman\textsuperscript{7}, so that it takes the value 0 under additivity and 1 under multiplicativity. A unified index is particularly convenient for comparing and finding patterns from the interactions between multiple pairs of risk factors.

Complex diseases such as schizophrenia, depression, diabetes, and coronary heart disease are determined by the joint effect of a confluence of numerous genetic and environmental factors\textsuperscript{8,9}. Understanding how statistical interaction arises under multifactorial etiology requires a conceptual framework that links the joint contributions of multiple risk factors to disease occurrence. Rothman (1976) proposed the sufficient cause model, in which disease occurs when all the component risk factors constituting at least one sufficient cause are present\textsuperscript{10,11}. However, under this sufficient cause framework, to understand the interaction between two factors (A and B) within a set of \(K\) binary risk factors, each of the \(2^K\) possible exposure patterns would need to be identified as being a sufficient cause or not, which is not feasible when \(K\) is large.

The liability-threshold model provides an alternative and more tractable way for representing multifactorial disease risk\textsuperscript{12,13}. This model links the contributions of multiple factors to a binary disease outcome by a latent intermediate variable, liability (denoted as \(L\)), which is determined by the additive contributions of multiple factors. Disease occurs when \(L\) exceeds a threshold. While \(L\) is usually assumed to be normal, this assumption can be relaxed and alternative distributions specified. Furthermore, multiple liabilities can be introduced, representing alternative pathways to disease. Two different risk factors may contribute to the same liability, or to two different liabilities. The liability-threshold model thus offers a simple, intuitive and flexible framework for specifying the relationship between risk factors and disease.

The second aim of this study is to explore the behaviour of our proposed interaction index under a range of different causal scenarios, varying the baseline disease risk, the risk factor effect size, the form of the liability distribution, and when the risk factors influence different liabilities, whether disease occurrence requires one or both liabilities to exceed their thresholds. The results of this exploration may tell us which underlying scenarios are consistent, and which are not consistent, with an observed interaction index value.

For the proposed interaction index to be applied to real data, we need to derive an estimator with favorable properties and to obtain its standard error. Furthermore, as the interaction index is a ratio, its estimator (or the standard error of its estimator) may be unstable when the denominator is close to 0. The third aim of this study is to evaluate the resampling properties of estimators of the interaction index under different study designs, followed by constructing a bias-corrected estimate and calculating its standard error, accompanied by an indicator for likely instability. We have implemented these procedures in an R package \textit{InteractIndex} (\url{https://github.com/LIZELUAN/InteractIndex}) to facilitate the application of the proposed index to real data.

\section*{Material and Methods}

\subsection*{Interaction Index -- Definition}

Consider a binary disease outcome \(D \in \{0,1\}\) and the two binary risk factors of interest \(A, B \in \{0,1\}\), with 0 for absence and 1 for presence. Denote \(p_{AB} = P(D = 1 \mid A,B)\) the disease risk for each exposure combination. Thus, there are disease risks under four different combinations of \(A\) and \(B\): \(p_{00}\), \(p_{01}\), \(p_{10}\) and \(p_{11}\). Assume each risk factor alone increases the disease risk, that is, \(p_{01} > p_{00}\) and \(p_{10} > p_{00}\).

An additive measure of effect size on risk, relative to the baseline risk \(p_{00}\), is the excess risk (or risk difference), \(ER_{AB} = p_{AB} - p_{00}\). Similarly, a multiplicative measure of effect size on risk is the relative risk (or risk ratio), \(RR_{AB} = p_{AB} / p_{00}\). Both these measures lead naturally to a third measure, the relative excess risk:
\begin{equation}
{RER}_{AB} = \frac{ER_{AB}}{p_{00}} = RR_{AB} - 1
\tag{1}
\end{equation}

An interaction measure on the additive scale is the Excess Risk due to Interaction (ERI)\textsuperscript{7}, which quantifies the extent to which the joint effect of two factors on risk deviates from the sum of their individual effects:
\begin{equation}
ERI = ER_{11} - (ER_{01} + ER_{10}) = p_{11} - p_{10} - p_{01} + p_{00}
\tag{2}
\end{equation}
\(ERI = 0\) indicates no interaction on the additive scale, \(ERI > 0\) indicates super-additive interaction, and \(ERI < 0\) indicates sub-additive interaction.

Similarly, an interaction measure on the multiplicative scale is the Relative Risk due to Interaction (\(RRI\))\textsuperscript{7}:
\begin{equation}
RRI = \frac{RR_{11}}{RR_{10} RR_{01}} = \frac{p_{11} p_{00}}{p_{10} p_{01}}
\tag{3}
\end{equation}
\(RRI = 1\) indicates no interaction on the multiplicative scale; \(RRI > 1\) indicates super-multiplicative interaction, while \(RRI < 1\) indicates sub-multiplicative interaction.

When relative risks but not excess risks are available, interaction on the additive scale can be expressed using \(RERI\)\textsuperscript{7}:
\begin{equation}
RERI = RER_{11} - (RER_{01} + RER_{10}) = RR_{11} - RR_{10} - RR_{01} + 1
\tag{4}
\end{equation}

To quantify the interaction between two binary risk factors on both the additive and multiplicative scales of risk effects, we propose the following Interaction Index \((I_I)\):
\begin{equation}
I_I = \frac{p_{11} - p_{10} - p_{01} + p_{00}}
{\left(\frac{p_{10}p_{01}}{p_{00}}\right) - p_{10} - p_{01} + p_{00}}
= \frac{p_{11} - p_{10} - p_{01} + p_{00}}
{(p_{10} - p_{00})(p_{01} - p_{00})/p_{00}}
\tag{5}
\end{equation}
This index can be re-expressed more simply in terms of relative risks as:
\begin{equation}
I_I = \frac{RR_{11} - RR_{10} - RR_{01} + 1}
{(RR_{10} - 1)(RR_{01} - 1)}
\tag{6}
\end{equation}
It can also be re-expressed even more simply in terms of relative excess risks as:
\begin{equation}
I_I = \frac{RERI}{RER_{01} RER_{10}}
\tag{7}
\end{equation}

The range of \(I_I\) (the real line \(\mathbb{R}\)) is demarcated by two key reference points: 0 for an exactly additive joint effect; and 1 for an exactly multiplicative joint effect. \(I_I\) hence can provide indications of five different interaction patterns on a unified scale of disease risk (Figure~1): below additive (\(I_I < 0\)), additive (\(I_I = 0\)), between additive and multiplicative (i.e., in between) (\(0 < I_I < 1\)), multiplicative (\(I_I = 1\)), and above multiplicative (\(I_I > 1\)). For the derivation of the interpretation of \(I_I\), see Supplementary Material, Section~1.

\subsection*{Behaviour Evaluation of the Interaction Index under a Liability-Threshold Model}

To evaluate the behaviour of \(I_I\) under different etiological structures, we adopt a liability-threshold model. Let \(a\) and \(b\) denote the effect sizes of factors \(A\) and \(B\).

When both risk factors \(A\) and \(B\) contribute to the same liability \(L\), we have:
\begin{equation}
L = aA + bB + C,
\tag{8}
\end{equation}
where residual \(C\) represents the remaining effects on liability, independent of \(A\) and \(B\). Disease occurs if and only if \(L\) exceeds the threshold \(t\).

Alternatively, when there are two different liabilities for the same outcome, and \(A\) and \(B\) each contribute to one of the two liabilities, we have:
\begin{equation}
L_1 = aA + C_1, \qquad L_2 = bB + C_2,
\tag{9}
\end{equation}
where the residuals \(C_1\) and \(C_2\) again represent the contributions of other variables. We considered two possible scenarios: Either-Or, in which the disease occurs when either liability exceeds its corresponding threshold, and Both-And, in which the disease occurs only when both liabilities exceed their corresponding thresholds.

For each scenario, we evaluated \(I_I\) (calculated from \(p_{AB}\) expressions, using Equation~(5)) under different residual distributions (uniform, normal, logistic and log-normal at different degrees of skewness), altering threshold \(t\) and effect sizes \(a\) and \(b\), in the liability-threshold model (to simplify visual representations, we assumed \(a = b\)). The corresponding \(p_{AB}\) expressions are provided in Table~1 (for the detailed setting and deductions, see Supplementary Material, Section~2).

\subsection*{Sample Estimator of Interaction Index}

To estimate \(I_I\) from case-control or cohort sample data, let \(x_{AB}\) and \(y_{AB}\) denote the numbers of cases and controls, respectively, for exposure combination \((A,B)\) in a \(2 \times 2 \times 2\) contingency sample table (Table~2). The odds ratios relative to baseline can be estimated as:
\begin{equation}
\widehat{OR}_{AB} = \frac{x_{AB}/y_{AB}}{x_{00}/y_{00}}
\tag{10}
\end{equation}

Alternatively, odds ratios can be estimated from the logistic regression on the sample data\textsuperscript{14}:
\begin{equation}
\log \frac{P(D = 1 \mid A,B)}{1 - P(D = 1 \mid A,B)}
= {\beta}_0 + {\beta}_1 A + {\beta}_2 B + {\beta}_3 AB,
\tag{11}
\end{equation}
The estimated beta coefficient vector \(\hat{\boldsymbol{\beta}} = (\hat{{\beta}}_0, \hat{{\beta}}_1, \hat{{\beta}}_2, \hat{{\beta}}_3)^{\top}\) can be obtained by Maximum Likelihood Estimation (MLE) or Penalized Likelihood Estimation (PLE) (especially for sparse cell counts)\textsuperscript{15,16}. Then
\begin{equation}
\widehat{{OR}}_{10} = e^{\hat{{\beta}}_1}, \qquad
\widehat{{OR}}_{01} = e^{\hat{{\beta}}_2}, \qquad
\widehat{{OR}}_{11} = e^{\hat{{\beta}}_1 + \hat{{\beta}}_2 + \hat{{\beta}}_3}.
\tag{12}
\end{equation}
If the population baseline risk \(p_{00}\) is known or can be estimated, the corresponding relative risk can be estimated by
\begin{equation}
\widehat{RR}_{AB} = \frac{\widehat{OR}_{AB}}{1 + p_{00}(\widehat{OR}_{AB} - 1)}
\tag{13}
\end{equation}
Substitution \(\widehat{RR}_{AB}\) into Equation~(6) gives
\begin{equation}
\widehat{I_I} = \frac{\widehat{RR}_{11} - \widehat{RR}_{10} - \widehat{RR}_{01} + 1}
{(\widehat{RR}_{10} - 1)(\widehat{RR}_{01} - 1)}
\tag{14}
\end{equation}
In either formulation, \(\widehat{I_I}\) is a smooth plug-in function. Under regularity conditions when the denominator \((RR_{10} - 1)(RR_{01} - 1)\) is far from zero, we have
\begin{equation}
\sqrt{n}\left(\widehat{I_I} - I_I\right) \overset{d}{\longrightarrow} N(0, \sigma^2),
\tag{15}
\end{equation}
where the variance estimation of \(\widehat{I_I}\) is described in the next part.

\subsection*{Variance Estimators for Interaction Index Statistic}

To estimate the variance of the statistic \(\widehat{I_I}\) from the sample, we use two different techniques: the jackknife estimator of variance, and the first-order delta method.

\subsubsection*{Variance Estimator by Jackknife}

We estimate the variance of \(\widehat{I_I}\) using the delete-one jackknife statistic\textsuperscript{17}. Let \(\widehat{I_I}_{(i)}\) denote the estimator after removing the observation \(i\), the jackknife variance estimator of \(\widehat{I_I}\) is:
\begin{equation}
\widehat{\operatorname{Var}}^{J}(\widehat{I_I})
= \frac{n-1}{n}\sum_{i=1}^{n}
\left(\widehat{I_I}_{(i)} - \widehat{I_  I}_{(\cdot)}\right)^2,
\tag{16}
\end{equation}
where
\begin{equation}
\widehat{I_I}_{(\cdot)} = \frac{1}{n}\sum_{i=1}^{n}\widehat{I_I}_{(i)}.
\tag{17}
\end{equation}
As the sample data can be organized as a \(2 \times 2 \times 2\) contingency table (Table~2), the jackknife variance estimator can be computed using only eight distinct leave-one-out values (see Supplementary Material, Section~3.1).

We also applied Efron's correction to reduce the bias of the jackknife variance estimator (see Supplementary Material, Section~3.2)\textsuperscript{18}.

\subsubsection*{Variance Estimator by First-order Delta Method}

The variance of \(\widehat{I_I}\) is also estimated by the first-order delta method via a first-order Taylor expansion\textsuperscript{19,20}. Let \(\hat{\boldsymbol{\beta}}\) denote the estimated beta coefficient vector from the sample by the logistic regression model in Equation~(11), and \(\widehat{\Sigma}_{\hat{\boldsymbol{\beta}}}\) its estimated covariance matrix. Because \(\widehat{I_I}\) can be considered as a nonlinear function of \(\hat{\boldsymbol{\beta}}\), denote \(\widehat{I_I}\) as \(f(\hat{\boldsymbol{\beta}})\). The variance of \(\widehat{I_I}\) can be approximated by
\begin{equation}
\widehat{\operatorname{Var}}^{D}\big(\widehat{I_I}\big)
\approx \nabla f(\hat{\boldsymbol{\beta}})^{\top}
\widehat{\Sigma}_{\hat{\boldsymbol{\beta}}}
\nabla f(\hat{\boldsymbol{\beta}}),
\tag{18}
\end{equation}
where \(\nabla f(\hat{\boldsymbol{\beta}})\) is the gradient of \(f(\hat{\boldsymbol{\beta}})\) with respect to \(\hat{\boldsymbol{\beta}}\) (for the complete derivation of \(\nabla f(\hat{\boldsymbol{\beta}})\) through chain rules, see Supplementary Material, Section~3.3).

\subsection*{Bias Estimators for Interaction Index Statistic}

\subsubsection*{Bias Estimator by Jackknife}

Besides variance estimation, the jackknife method also provides a nonparametric estimator of bias\textsuperscript{21,22}. For sample size \(n\), jackknife bias estimator for \(\widehat{I_I}\) is:
\begin{equation}
\widehat{\operatorname{Bias}}_j(\widehat{I_I})
= (n-1)(\widehat{I_I}_{(\cdot)} - \widehat{I_I}_{(i)}),
\tag{19}
\end{equation}
Then we can obtain the jackknife bias-corrected \(\widehat{I_I}\), denoted as \(\widetilde{I_I}^{(j)}\):
\begin{equation}
\widetilde{I_I}^{(j)}
= \widehat{I_I}_{(i)} - (n-1)\widehat{I_I}_{(\cdot)}.
\tag{20}
\end{equation}

\subsubsection*{Bias Estimator by Second-order Delta Method}

The second-order delta method approximates a function via a second-order Taylor series to derive the bias estimator of the statistic\textsuperscript{23}. Here, for the second-order delta method, we neglect the finite-sample bias of \(\hat{\boldsymbol{\beta}}\) derived from the logistic model in Equation~(11), and treat it as approximately unbiased with respect to the true parameters \(\boldsymbol{\beta}\), i.e. \(E[\hat{\boldsymbol{\beta}}] = \boldsymbol{\beta}\). Then the bias of \(\widehat{I_I}\) can be estimated as:
\begin{equation}
\widehat{\operatorname{Bias}}_d\big(\widehat{I_I}\big)
= \frac{1}{2}\operatorname{tr}\left(\mathbf H_f(\hat{\boldsymbol{\beta}})\widehat{\Sigma}_{\hat{\boldsymbol{\beta}}}\right),
\tag{21}
\end{equation}
where \(\mathbf H_f(\hat{\boldsymbol{\beta}})\) is the Hessian matrix consisting of second derivatives of \(\widehat{I_I}\) to \(\hat{\boldsymbol{\beta}}\) (for its mathematical expression, see Supplementary Material, Section~4.1). Then we can obtain the bias-corrected \(\widehat{I_I}\) denoted as \(\widetilde{I}_I^{(d)}\):
\begin{equation}
\widetilde{I}_I^{(d)}
= \widehat{I_I} - \widehat{\operatorname{Bias}}_d(\widehat{I_I})
= \widehat{I_I} - \frac{1}{2}\operatorname{tr}\left(\mathbf H_f(\hat{\boldsymbol{\beta}})\widehat{\Sigma}_{\hat{\boldsymbol{\beta}}}\right).
\tag{22}
\end{equation}

\subsection*{Variance Estimation for Bias-corrected Interaction Index Statistics}

We also estimate the variance of \(\widetilde{I}_I^{(d)}\) and \(\widetilde{I}_I^{(j)}\). The jackknife method (original, Efron-corrected) is used to estimate the variance of these two bias-corrected statistics separately, treating them as the new statistics. The variance of \(\widetilde{I}_I^{(d)}\) is also estimated by the first-order delta method (for the related calculations, see Supplementary Material, Section~5.1).

\subsection*{Model Design for Simulation Studies in Rare Disease}

To evaluate the performance of \(\widehat{I_I}\), \(\widetilde{I}_I^{(d)}\) and \(\widetilde{I}_I^{(j)}\) and their variance estimators, we conduct a simulation study for rare disease. The sample data-generating process involves two linked models, a fixed population model and a sampling model. The parameter definitions for each model are provided in Table~3.

\subsubsection*{Population Model}

We define the population model for rare disease with the binary disease outcome \(D\) under two independent binary risk factors \(A, B \in \{0,1\}\). The population model is specified by the marginal frequencies \(\pi_A\) and \(\pi_B\), the true population odds ratios \(OR_{10}, OR_{01}\), and \(OR_{11}\), and the overall disease prevalence \(K\). The joint probability of an exposure combination \((A,B)\) is:
\begin{equation}
\omega_{AB} = (1-\pi_A)^{1-A}(\pi_A)^A \cdot (1-\pi_B)^{1-B}(\pi_B)^B.
\tag{23}
\end{equation}
Then the baseline risk \(p_{00}\), and the relative risks \(RR_{AB}\) can be yielded by the fixed-point principle (see Supplementary Material, Section~8). The population value of \(I_I\) is then obtained from Equation~(6).

\subsubsection*{Sampling Model}

Based on a case-control study, we simulated the sampling process using the fixed number of cases \((n_{\text{case}})\) and controls \((n_{\text{control}})\), for \(m\) independent simulation replicates.

Let \(\boldsymbol X = (X_{00}, X_{10}, X_{01}, X_{11})\) and \(\boldsymbol Y = (Y_{00}, Y_{10}, Y_{01}, Y_{11})\) denote the random exposure-cell counts among cases and controls, respectively. Their values correspond to the positions in the \(2 \times 2 \times 2\) table (Table~2). Due to the fixed population probabilities \(\omega_{AB|1}\) and \(\omega_{AB|0}\) from the population model, we have
\begin{equation}
\begin{array}{ll}
\text{Cases:} & (X_{00}, X_{10}, X_{01}, X_{11}) \sim
\text{Multinomial}(n_{\text{case}}; \omega_{00|1}, \omega_{01|1}, \omega_{10|1}, \omega_{11|1}), \\[1mm]
\text{Controls:} & (Y_{00}, Y_{10}, Y_{01}, Y_{11}) \sim
\text{Multinomial}(n_{\text{control}}; \omega_{00|0}, \omega_{01|0}, \omega_{10|0}, \omega_{11|0}).
\end{array}
\tag{24}
\end{equation}

\subsubsection*{Simulation Settings}

For the population model, we set \(K = 0.015\), \(\pi_A = 0.3\), \(\pi_B = 0.5\), \(OR_{01} = 2.8\), \(OR_{10} = 3.2\), \(OR_{11} = 8.6\), and yield \(I_I \approx 0.871\). For the sampling model, for each case-control ratio (ranging from 1:9 to 9:1) and each random seed in \([69, 42, 3047, 2025]\), 3,100 candidate replicates (sample size \(n = 3,000\)) were generated and the first 3,000 generated were retained for analysis, while for the extreme ratios 1:9 and 9:1, retention of samples additionally required a stability criterion:
\begin{equation}
z_{RR_{\min}} = \min\left(
\frac{\widehat{RR}_{10} - 1}{\widehat{SE}(\widehat{RR}_{10})},
\frac{\widehat{RR}_{01} - 1}{\widehat{SE}(\widehat{RR}_{01})}
\right) > 1.96.
\tag{25}
\end{equation}

Thus, for each case-control ratio, a total of \(m = 12,000\) simulation replicates were analysed. Parameters in the simulation settings are provided in Supplementary Table~S1. The rationale for the stability criterion for the Interaction Index was further examined in the extended simulations reported (see Supplementary Material, Section~7). In addition, Monte Carlo standard errors (MCSEs) were calculated to quantify the Monte Carlo uncertainty associated with the estimated finite-sample bias and sampling variance of the estimators arising from the finite number of simulation replicates\textsuperscript{24}.

\section*{Results}

\subsection*{Behaviour of the Interaction Index under Liability Models with Different Residual Distributions}

\subsubsection*{Risk Factors Contribute to the Same Liability}

When the two factors contribute to the same liability, the behaviour of \(I_I\) falls into three qualitatively distinct patterns, depending on the shape of the residual distribution (Figure~2). For a uniform residual, \(I_I\) remained at 0 over an initial range of effect sizes before decreasing to negative values due to the ceiling effect. For other symmetric or moderately skewed residual distributions (normal, logistic, and log-normal with skewness \(= 1\)), \(I_I\) decreased as either the effect sizes or \(p_{00}\) increased. At low \(p_{00}\) and small effect sizes, \(I_I\) remained close to 1. In contrast, for highly skewed log-normal residuals (skewness \(= 3, 9\)), \(I_I\) exhibited a non-monotonic pattern: as the effect sizes increased, \(I_I\) first increased and then decreased, and the turning point occurred at smaller effect sizes when \(p_{00}\) was higher. Moreover, the direction of change in \(I_I\) with \(p_{00}\) could be reversed compared with the symmetric case.

\subsubsection*{Risk Factors Contribute to the Different Liabilities}

We also explored the case in which the two risk factors contribute to the separate liabilities in the Either-Or (Figure~3A, 3C) and Both-And scenarios (Figure~3B, 3D). We assumed \(C_1, C_2\) follow a bivariate normal or log-normal distribution with a different correlation \(r\).

\textbf{Either-Or scenario.} For all distributions, \(I_I\) was always \(\leq 0\). At low \(p_{00}\), \(I_I\) remained close to 0; as \(p_{00}\) increased, \(I_I\) became more negative. The dependence of \(I_I\) on the effect sizes was modulated by \(r\): when \(r = 0\), \(I_I\) was independent of the effect sizes; when \(r > 0\), \(I_I\) increased with the effect sizes but at a decreasing rate. Moreover, \(I_I\) tended to be less influenced by the effect sizes for higher \(r\) or higher \(p_{00}\).

\textbf{Both-And scenario.} In this case, \(I_I\) was always \(\geq 1\). When \(r = 0\), for all distributions, \(I_I\) remained at 1 regardless of the effect sizes and \(p_{00}\). As \(r\) increased, \(I_I\) increased, so that \(I_I\) was above 1 whenever \(r > 0\). When \(r > 0\), as the effect sizes increased, \(I_I\) first increased at an accelerating rate, which was more pronounced when \(r\) or \(p_{00}\) or skewness was larger; then \(I_I\) reached a plateau, which was higher when \(p_{00}\) was lower, or when the skewness or \(r\) was larger. It was also found that when \(r > 0\) and the effect sizes were small, \(I_I\) increased as the \(p_{00}\) increased.

\subsection*{Distribution of the Interaction Index Estimators: Original vs Bias-corrected Estimators}

In our simulation results (for detailed simulation results, see Supplementary Table~S3), the original \(I_I\) estimator, \(\widehat{I_I}\), exhibited upward bias across all case-control designs, with substantially larger relative bias and variability under extremely imbalanced case-control designs (i.e., 1:9 and 9:1 designs) (Figure~4, Supplementary Table~S2). It is also noticeable that the distribution of \(\widehat{I_I}\) seemed much more right-skewed when the case-control ratio was extremely unbalanced (Figure~4A).

Both the jackknife bias correction and the second-order delta bias correction reduced the bias of \(\widehat{I_I}\), and their bias-corrected forms are \(\widetilde{I}_I^{(j)}\) and \(\widetilde{I}_I^{(d)}\), respectively (Figure~4B). For each case-control design, \(\widetilde{I}_I^{(j)}\) and \(\widetilde{I}_I^{(d)}\) showed highly overlapping density distributions (Figure~4A) and nearly identical relative bias (Figure~4B). Their relative biases were close to zero across most balanced and moderately imbalanced designs; under extreme imbalanced case-control designs, however, they present apparently negative relative bias, implying potential over-correction in extremely imbalanced designs. These two bias-corrected estimators also showed lower empirical variability than \(\widehat{I_I}\) (Figure~4C). Across all three \(I_I\) estimators, the MCSEs of the relative bias and empirical variance were generally small (Figure~4B--C, Supplementary Table~S2).

Overall, these results showed that both delta and jackknife bias correction yielded very similar performance and can strongly reduce the bias and enhance the stability of the \(I_I\) estimator, although they showed potential overcorrection under extreme case-control imbalance.

\subsection*{Comparison of Variance Estimators for the Interaction Index Statistic}

Three methods were evaluated for estimating the variance of \(\widehat{I_I}\): the first-order delta method, jackknife variance estimation, and Efron's correction of the jackknife variance estimator (Figure~5). The variance estimators generated by all three methods tended to be more unstable under extremely imbalanced designs (Figure~5C). For each case-control design, the delta and jackknife variance estimators showed similar density distributions and similar relative bias with respect to the empirical variance of \(\widehat{I_I}\) (Figure~5A). Under extreme case-control imbalance, both variance estimators showed much greater upward bias than those in other case-control ratios (Figure~5B). Across the intermediate case-control ratios, the bias of these two variance estimators did not follow a simple U-shaped pattern, and it could be related to higher-order terms in the expansion of bias (see Supplementary Material, Section~6). Efron's correction reduced both the variability and the bias of the jackknife variance estimators, and the improvement was particularly evident under extreme case-control designs (Figure~5B, 5C).

\subsection*{Comparison of Variance Estimators for Bias-Corrected Interaction Index Statistic}

Similar patterns were observed for variance estimation of \(\widetilde{I}_I^{(d)}\) and \(\widetilde{I}_I^{(j)}\) (Figure~6, 7). For \(\widetilde{I}_I^{(d)}\) and \(\widetilde{I}_I^{(j)}\), Efron's correction improved the performance of jackknife variance estimator, with the largest improvement again occurring under extreme imbalance. For these two bias-corrected estimators, similar fluctuations in the relative bias across the intermediate case-control ratios were observed for both the first-order delta method and the jackknife variance estimators, consistent with the pattern observed for the corresponding variance estimators of \(\widehat{I_I}\). These fluctuations seemed inherent to the bias structure of variance estimators and cannot be removed by bias correction of \(\widehat{I_I}\).

\subsection*{Stability and Applicable Range of the Interaction Index Estimator}

We also conducted extensive simulations to explore the sources of presence of outliers of \(\widehat{I_I}\) as well as its variance estimators (see Supplementary Material, Section~7). Two main sources were identified: unstable \(\widehat{RR}_{AB}\) due to sparse cell counts, and the sensitivity of \(\widehat{I_I}\) when its denominator approached \(0\)\textsuperscript{25}. In the latter case, insufficient numbers of cases or/and controls increase the instability of the denominator, therefore leading to the occurrence of more outliers of the variance and bias estimators, making bias correction and variance estimation unreliable, particularly Efron's correction, due to their computations strongly relying on \(\widehat{I_I}\). The extended simulations provided empirical support for \(z_{RR,\min} > 1.96\) as a practical stability criterion, as estimators satisfying this criterion showed substantially fewer extreme values and more stable bias correction and variance estimation.

\section*{Discussion}

In this study, we proposed the Interaction Index (\(I_I\)) as a unified framework for interpreting interaction between two binary risk factors on the disease-risk scale. By rescaling the excess relative risk due to interaction relative to that expected under pure multiplicativity, \(I_I\) places additive and multiplicative interaction on a continuous scale, with 0 and 1 representing pure additivity and pure multiplicativity, respectively. A structurally analogous measure, the additive-to-multiplicative linear effect scale (AMLES), was previously proposed by Diaz-Gallo et al.\ based on odds ratios\textsuperscript{26}. Although both measures share the same conceptual goal of locating interaction between additive and multiplicative reference patterns, AMLES operates on the odds scale, whereas \(I_I\) is defined directly from disease risks and expressed using relative risks. Importantly, our study extends this framework by characterizing the theoretical behaviour of \(I_I\) under diverse etiological settings and establishing methods for bias correction, variance estimation, and stability assessment of this index.

By enabling simultaneous interpretation of interactions on additive and multiplicative scales, \(I_I\) facilitates the determination of disease-prevention strategies by revealing how combinations of two risk factors influence the disease risk. For example, according to Equation~(7), when \(I_I\) indicates multiplicative interaction, the joint excess relative risk with the presence of both risk factors is the product rather than the sum of the excess relative risks associated with either risk factor alone, emphasizing the importance of preventing or eliminating at least one risk factor. This importance is even greater when \(I_I\) indicates above-multiplicative interaction, where the joint excess relative risk is even greater than the product.

\subsection*{Interpretation of the Interaction Index}

The interpretation or applicability of \(I_I\) is complicated in some scenarios. When either exposure is protective (\(RR_{10}\), \(RR_{01} < 1\)), the denominator becomes negative, making \(I_I\) difficult to interpret. In such cases, we recommend recoding the exposures so that neither is protective in the absence of the other, or using an alternative interaction measure without a denominator\textsuperscript{27}. When either \(RR_{10}\) or \(RR_{01}\) equals 1, the values of \(RR_{11}\) that correspond to additive effects (\(RR_{10} + RR_{01} - 1\)) and multiplicative effects (\(RR_{10}RR_{01}\)) are the same, which contradicts the property that \(I_I\) is 0 when effects are additive and 1 when effects are multiplicative.

The value of \(I_I\) is informative for underlying liability architecture, since each value is compatible with a limited number of underlying scenarios (Table~4). Nevertheless, to discriminate between the alternative scenarios that are all consistent with the same value of \(I_I\), additional information such as disease prevalence or effect sizes may be needed.

For example, when \(I_I \approx 0\), knowing that the disease is rare and the effects are small would suggest risk factors in independent pathways operating in an Either-Or fashion, if liabilities are approximately normal.

\subsection*{Statistical Performance of Estimators of the Interaction Index}

As a ratio, the original estimator \(\widehat{I_I}\) is positively biased and can be unstable\textsuperscript{25}. Even in moderately large samples, the bias and instability can be serious in extremely imbalanced designs. The problem arises when either the number of cases or controls is small, increasing the variability of \(\widehat{RR}_{10}\) and \(\widehat{RR}_{01}\), such that they may take values close to 1 and result in a very small denominator. Our simulations showed that both the jackknife and the second-order delta approximation methods succeeded in reducing bias. These methods also reduced the estimation variance, which is somewhat surprising in view of the bias--variance trade-off\textsuperscript{28}. One possible explanation is that bias correction weakens the influence of moderately extreme outliers, enhancing the stability of the estimator.

Among the 3 variance estimators of \(\widehat{I_I}\) and its two bias-corrected forms, the jackknife method with Efron's correction had the lowest bias and variability. However, the jackknife and first-order delta methods may be preferred to ensure a conservative variance estimator in the context of hypothesis testing.

Our simulations also highlighted stability issues when the denominator of \(\widehat{I_I}\) approaches \(0\)\textsuperscript{25}. We recommend using \(z_{RR_{\min}} > 1.96\) as a practical stability criterion for the use of \(\widehat{I_I}\). When this condition is not met, other interaction measures without a denominator, such as RERI, can be used.

\subsection*{Limitations and Future Work}

Our index is currently limited to the simple situation of binary risk factors without covariates. Further work is needed to extend it to other discrete (e.g. genotype) or continuous risk factors, and to data with covariates.

While the effects of risk factors are more likely to be additive on an unbounded continuous liability scale than on the bounded risk scale, there is no guarantee of additivity even on the liability, as we have assumed. This issue is addressed to some extent by our inclusion of models with two separate liabilities that are not additive in their relationship to the single overall liability to the disease (see Supplementary Material: Section~2.3). In heritability studies which assume a single disease liability, such non-additivity would manifest as interactions on the liability scale. Nevertheless, if liability does represent an underlying quantitative trait, then the additivity assumption may be justified, since studies across plants and animals have indicated that genetic influences on most quantitative traits are largely additive\textsuperscript{29}.

We considered only a limited number of the many possible distributions for the residual variation in liability. Our chosen distributions cover 2 important deviations from the normal: skewness and platykurtosis, as exemplified by the log-normal and the uniform distributions. In nature, skewness may arise from the presence of rare deleterious variants of large effect, while platykurtosis may occur when the overall liability is an approximately equal mixture of normals with different means.

Another limitation of the proposed interaction index is that it considers only 2 factors. On the other hand, for studies involving multiple risk factors, we can compute \(I_I\) for all possible pairs of risk factors and represent the results as a matrix of interaction statistics, which may be subjected to clustering or other methods to reveal underlying structures. Such an analysis may support a single underlying liability of the disease, or separate liabilities influenced by different risk factors. Such analyses may become increasingly feasible with the establishment of biobanks with comprehensive data on genetic and environmental risk factors.

\newpage
\textbf{Tables}
\input{table}

\newpage
\textbf{Figures}
\input{figure}

\end{document}

%% file: table.tex
\begin{table}[H]
\centering
\small
\setlength{\tabcolsep}{4pt}
\renewcommand{\arraystretch}{1.8}
\renewcommand{\tabularxcolumn}[1]{m{#1}}
\caption{Expression of disease risk conditional on exposure status under different scenarios and residual distributions.}
\label{tab:combined_pAB}
\begin{tabularx}{\dimexpr\textwidth+3em\relax}{>{\centering\arraybackslash}m{2cm} >{\centering\arraybackslash}m{3cm} >{\centering\arraybackslash}X}
\toprule
Scenario & Residual ($C$) Distribution & Conditional Disease Risk ($p_{AB}$) \\
\midrule
\multirow{4}{*}{\parbox{2cm}{\centering Same Liability}}
& Uniform 
& $\begin{cases}
1, & \text{if} \ t-aA-bB<-c,\\[1pt]
\tfrac{1}{2} - \tfrac{t-aA-bB}{2c}, & \text{if} \ |t-aA-bB|\le c,\\[2pt]
0, & \text{if} \ t-aA-bB>c.
\end{cases}$ \\
& Normal 
& $1-\Phi(t-aA-bB)$ \\
& Logistic 
& $\dfrac{1}{1 + e^{(t-aA - bB)/s}}$ \\
& Standardized Log-normal 
& $1 - \Phi\!\left( \tfrac{\sigma^2/2 + \ln\!\left(1 + (t-aA-bB)\sqrt{e^{\sigma^2}-1}\right)}{\sigma} \right)$ \\
\addlinespace[4pt]
\midrule
\addlinespace[4pt]
\multirow{2}{*}{\parbox{2cm}{\centering Different Liabilities\\Either--Or}}
& Bivariate Normal 
& $1 - \Phi_2\left( t_{1} - aA,t_{2} - bB;r \right)$ \\
& Standardized Bivariate Log-Normal 
& $\begin{aligned}
& 1 - \Phi_2\!\left( \tfrac{\sigma^2/2 + \ln\!\left(1 + (t_1 - aA)\sqrt{e^{\sigma^2}-1}\right)}{\sigma},\right. \left.\tfrac{\sigma^2/2 + \ln\!\left(1 + (t_2 - bB)\sqrt{e^{\sigma^2}-1}\right)}{\sigma}; \rho \right)
\end{aligned}$ \\
\addlinespace[4pt]
\midrule
\addlinespace[4pt]
\multirow{2}{*}{\parbox{2cm}{\centering Different Liabilities\\Both--And}}
& Bivariate Normal 
& $1 + \Phi_2\left( t_{1} - aA,t_{2} - bB;r \right) - \Phi\left( t_{1} - aA\right) - \Phi\left( t_{2} - bB \right)$ \\
& Standardized Bivariate Log-Normal 
& $\begin{aligned}
&1 + \Phi_2\!\left( \tfrac{\sigma^2/2 + \ln\!\left(1+(t_1-aA)\sqrt{e^{\sigma^2}-1}\right)}{\sigma},\right.\textstyle \left. \tfrac{\sigma^2/2 + \ln\!\left(1+(t_2-bB)\sqrt{e^{\sigma^2}-1}\right)}{\sigma}; \rho \right) \\ 
&\ - \Phi\!\left( \tfrac{\sigma^2/2 + \ln\!\left(1+(t_1-aA)\sqrt{e^{\sigma^2}-1}\right)}{\sigma} \right)
- \Phi\!\left( \tfrac{\sigma^2/2 + \ln\!\left(1+(t_2-bB)\sqrt{e^{\sigma^2}-1}\right)}{\sigma} \right)
\end{aligned}$ \\
\bottomrule
\end{tabularx}

\vspace{0.5em}
\begin{minipage}{\textwidth}
\footnotesize
\noindent\textit{Notes.} $\Phi(\cdot)$ denotes the standard normal CDF and
$\Phi_2(\cdot,\cdot;r)$ denotes the bivariate standard normal CDF with correlation $r$.
For the uniform distribution, $c$ is chosen such that $\operatorname{Var}(C)=1$. For the logistic distribution,
the scale parameter $s$ is chosen such that $\operatorname{Var}(C)=1$.
For both the standardized uni-variate and bivariate log-normal distributions, $\sigma$ is chosen to
match the target skewness, and the argument of the logarithm must be positive.
For the standardized bivariate log-normal distribution, $\rho$ is derived from
the setting $r$.
\end{minipage}
\end{table}

\newpage

\begin{table}[H]
\centering
\caption{Conceptual \(2 \times 2 \times 2\) table describing the notation for cell counts}
\label{tab:2x2x2}
\renewcommand{\arraystretch}{1.3}
\setlength{\tabcolsep}{8pt}
\begin{tabular}{!{\vrule width 1.2pt}c!{\vrule width 1.2pt}c|c!{\vrule width 1.2pt}c|c!{\vrule width 1.2pt}}
\Xhline{1.2pt}
\multirow{2}{*}{\diagbox[width=11em]{Disease~Status}{Exposures}} & \multicolumn{2}{c!{\vrule width 1.2pt}}{\(A=0\)} & \multicolumn{2}{c!{\vrule width 1.2pt}}{\(A=1\)} \\
\cline{2-5}
  & \(B=0\) & \(B=1\) & \(B=0\) & \(B=1\) \\
\Xhline{1.2pt}
1 & \(x_{00}\) & \(x_{01}\) & \(x_{10}\) & \(x_{11}\) \\
\hline
0 & \(y_{00}\) & \(y_{01}\) & \(y_{10}\) & \(y_{11}\) \\
\Xhline{1.2pt}
\end{tabular}
\end{table}

\newpage

\begin{table}[H]
\centering
\caption{\label{tab:widgets}Key parameters for Simulation Setting.}
\def\arraystretch{1.2}
\begin{tabular}{l p{3in}}
\hline
$I_I$ & Interaction Index \\
$D$ & Disease outcome, $D \in \{0,1\}$ (1 for disease present, 0 for absent)\\
$A$ & Binary risk factor, $A \in \{0,1\}$ (1 for present, 0 for absent)\\
$B$ & Binary risk factor, $B \in \{0,1\}$ (1 for present, 0 for absent) \\
Parameter in population model  \\
$K$ & Population disease prevalence \\ 
$\pi_{A}$ & Marginal frequency of factor $A$\\
$\pi_{B}$ & Marginal frequency of factor $B$\\
$\omega_{AB}$ & Joint frequency of the exposure combination $(A,B)$\\
$\omega_{AB|D}$ & Joint frequency of $(A,B)$ given disease status $D$\\
$p_{AB}$ & Disease risk conditional on $(A,B)$, i.e., $P(D=1 \mid A,B)$\\
$OR_{AB}$ & Population odds ratio for $(A,B)$ versus the reference $(A=0,B=0)$.\\
$RR_{AB}$ & Population relative risk for $(A,B)$ versus the reference $(A=0,B=0)$\\ 

Parameter in sampling model \\
$m$ & number of simulated samples (replicates) \\
$n$ & sample size per sample (replicate) \\
$n_{case}$ & number of cases in each sample \\
$n_{control}$ & number of controls in each sample \\
seed & Random seed for reproducibility \\
\hline
\end{tabular}

\end{table}

\newpage

\begin{table}[htbp]
\centering
\caption{Summary of scenarios consistent with different ranges of $I_I$ values, classified by whether the two risk factors affect the same liability or different liabilities.}
\label{tab:ii_scenarios}
\renewcommand{\arraystretch}{1.45}
\begin{tabularx}{\textwidth}{@{} >{\bfseries}l >{\raggedright\arraybackslash}X >{\raggedright\arraybackslash}X @{}}
\toprule
\textbf{Value of $I_I$} & \textbf{Same Liability} & \textbf{Different Liabilities} \\
\midrule
$I_I < 0$ & Common disease and large effect sizes & Either--Or scenario for common disease \\
\addlinespace[4pt]
$I_I \approx 0$ & Uniform residual and small-to-moderate effect sizes \newline Normal/logistic/log-normal residual and large effect sizes & Either--Or scenario for rare disease \\
\addlinespace[4pt]
$0 < I_I < 1$ & Normal/logistic/log-normal residual and small-to-moderate effect sizes & --- \\
\addlinespace[4pt]
$I_I \approx 1$ & Normal/logistic/log-normal residual and small effect sizes for rare disease & Both--And scenario with independent liabilities \newline Both--And scenario with small effect sizes for rare disease  \\
\addlinespace[4pt]
$I_I > 1$ & Strongly skewed log-normal residual & Both--And scenario with correlated liabilities and large effect sizes for common disease \\
\bottomrule
\end{tabularx}
\end{table}

%% file: figure.tex
\begin{figure}[H]
    \centering
    \includegraphics[width=0.5\linewidth]{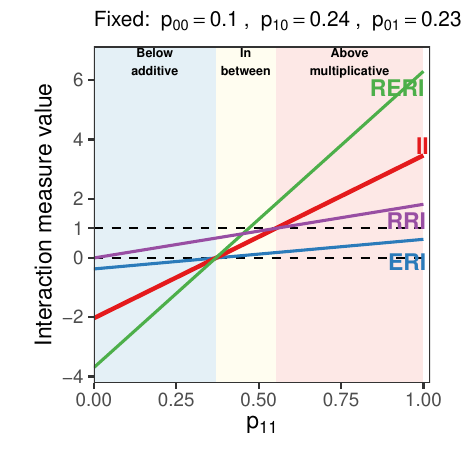}
    \caption{Four interaction measures as functions of \(p_{11}\) with fixed risks of \(p_{00}\), \(p_{10}\), and \(p_{01}\).
Three different colored regions indicate below-additive (blue), in-between (yellow), and above-multiplicative (red) interaction, separated by two vertical boundaries: the left boundary at \(p_{11}=p_{10}+p_{01}-p_{00}\) (corresponding to \(ERI=RERI=0\) and \(I_I=0\)) for pure additivity, and the right boundary at \(p_{11}=p_{10}p_{01}/p_{00}\) (corresponding to \(RRI=1\) and \(I_I=1\)) for pure multiplicativity. All interaction measures increase monotonically with \(p_{11}\). Abbreviations: ERI, excess risk due to interaction; RERI, relative excess risk due to interaction; RRI, relative risk due to interaction.}
    \label{fig:placeholder}
\end{figure}

\newpage

\begin{figure}[H]
    \centering
    % 图 A 和 B 并排
    \begin{tikzpicture}
        % 图 A
        \node[anchor=south west, inner sep=0] (imageA) at (0,0) {
        \includegraphics[width=0.45\textwidth]{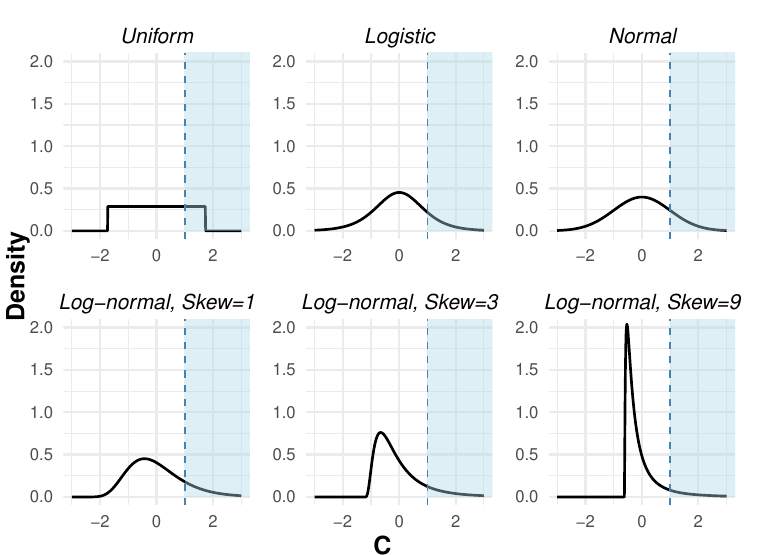}
        };
        % 图 A 标签
        \node[anchor=south west, yshift=0.1em] at (imageA.north west) {\large\textbf{A}};
        
        % 图 B
        \node[anchor=south west, inner sep=0] (imageB) at (0.45\textwidth,0) {
        \includegraphics[width=0.52\textwidth]{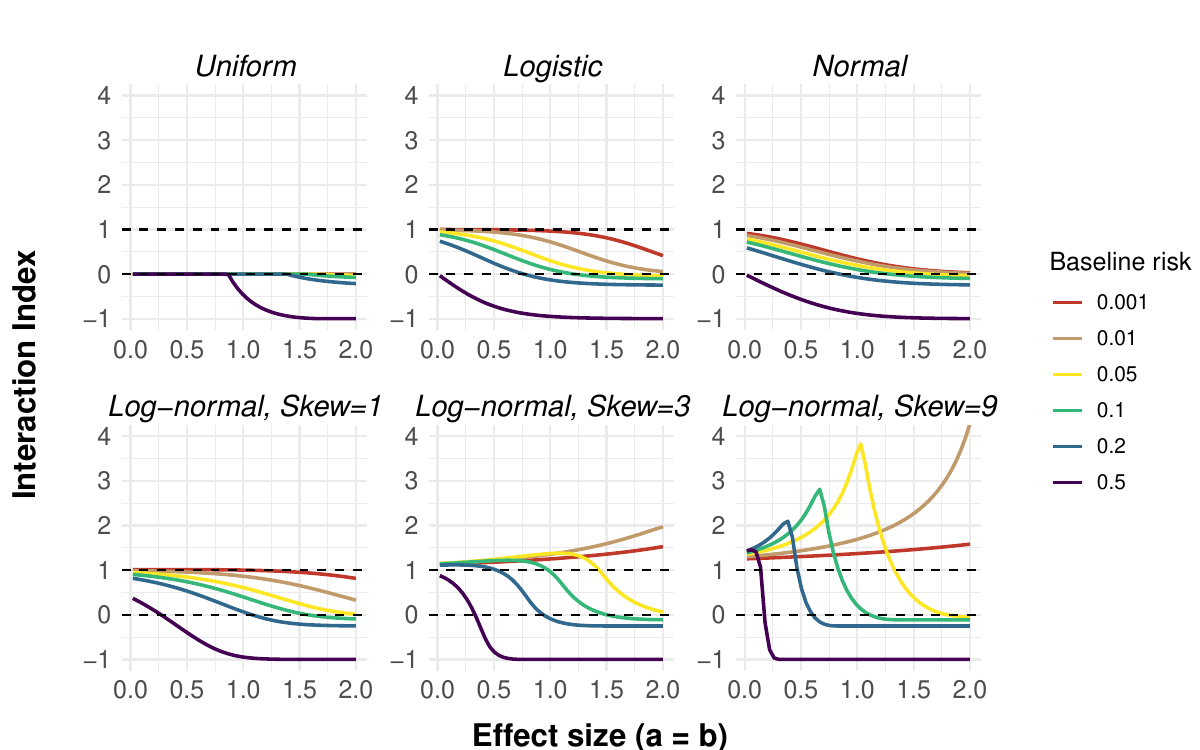}
        };
        % 图 B 标签
        \node[anchor=south west, yshift=0.1em] at (imageB.north west) {\large\textbf{B}};
    \end{tikzpicture}
    \caption{Interaction index $I_I$ for two risk factors affecting the same liability. The residual liability $C$ follows uniform, normal, logistic, or standardized log-normal distributions (skewness = 1, 3, 9), each with mean 0 and variance 1.\\ 
\textbf{(A)} Probability density functions of each residual distribution. \\
\textbf{(B)} $I_I$ values as the effect size varies from 0 to 2 for each residual distribution.}

    \label{fig:combined_figures}
\end{figure}

\newpage

\begin{figure}[H]
    \centering
    
    % 图 A 和 B 并排
    \begin{tikzpicture}
        % 图 A
        \node[anchor=south west, inner sep=0] (imageA) at (0,0) {
        \includegraphics[width=0.5\textwidth]{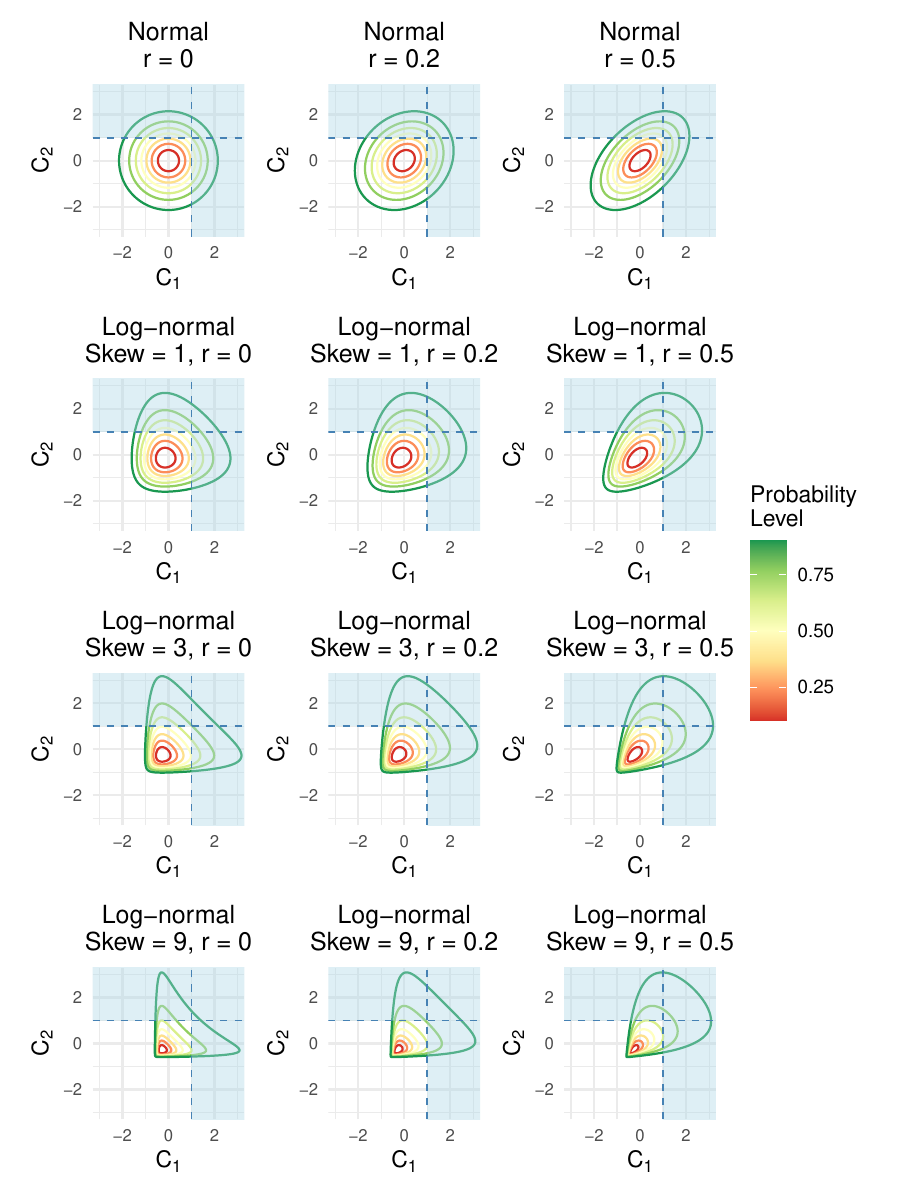}
        };
        % 图 A 标签
        \node[anchor=south west, yshift=0.1em] at (imageA.north west) {\large\textbf{A}};
        
        % 图 B
        \node[anchor=south west, inner sep=0] (imageB) at (0.52\textwidth,0) {
        \includegraphics[width=0.5\textwidth]{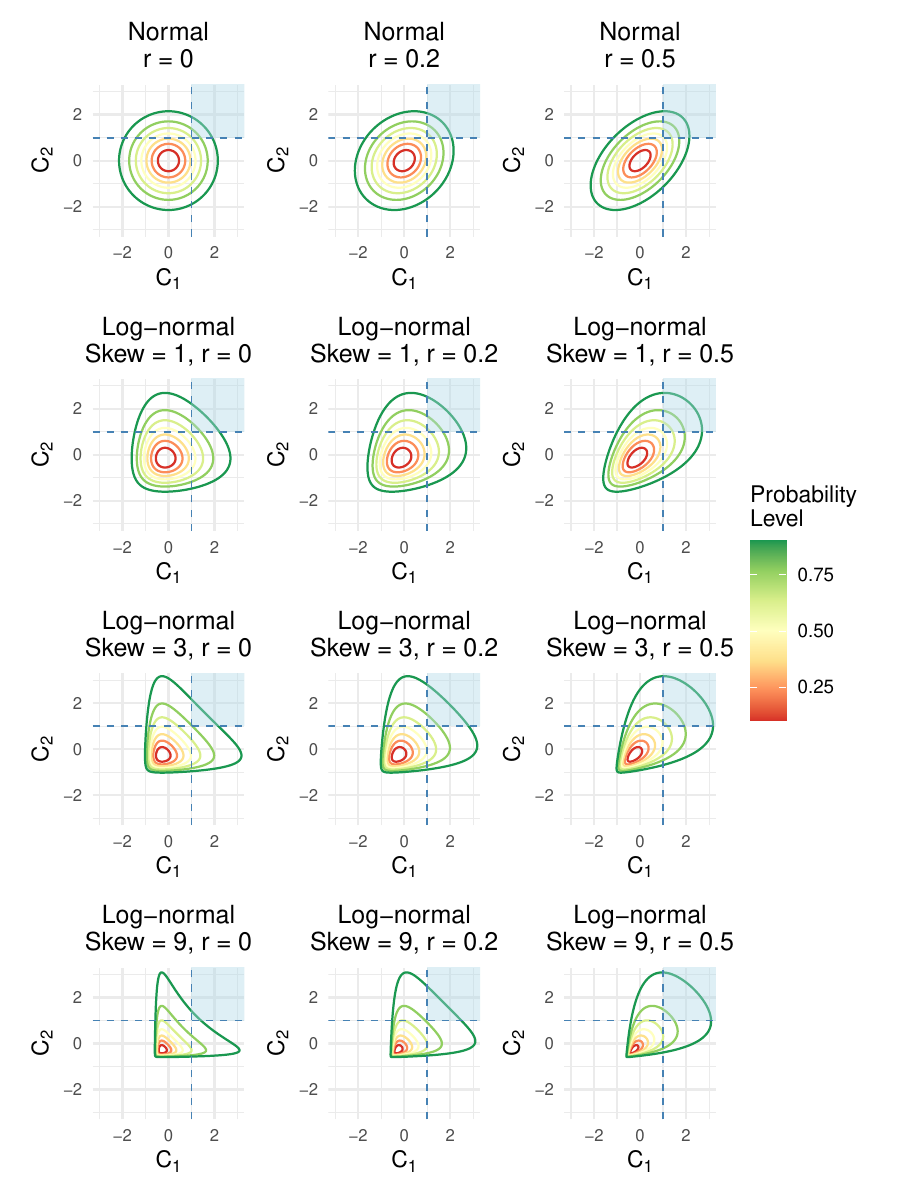}
        };
        % 图 B 标签
        \node[anchor=south west, yshift=0.1em] at (imageB.north west) {\large\textbf{B}};
    \end{tikzpicture}
    
    %\vspace{0.5cm} % 添加垂直间距
    
    % 图 C 和 D 并排
    \begin{tikzpicture}
        % 图 C
        \node[anchor=south west, inner sep=0] (imageC) at (0,0) {
        \includegraphics[width=0.5\textwidth]{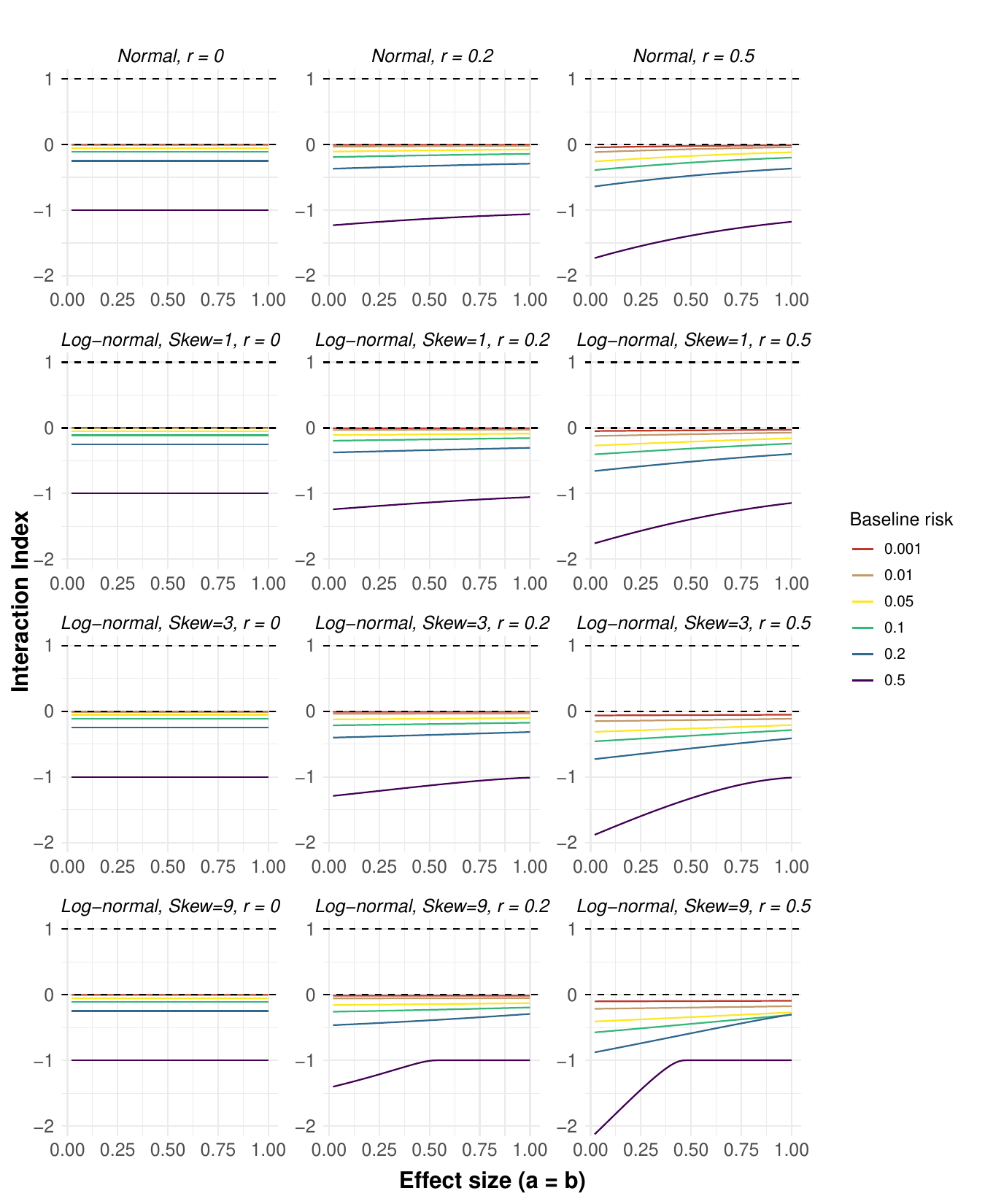}
        };
        % 图 C 标签
        \node[anchor=south west, yshift=0.1em] at (imageC.north west) {\large\textbf{C}};
        
        % 图 D
        \node[anchor=south west, inner sep=0] (imageD) at (0.52\textwidth,0) {
        \includegraphics[width=0.5\textwidth]{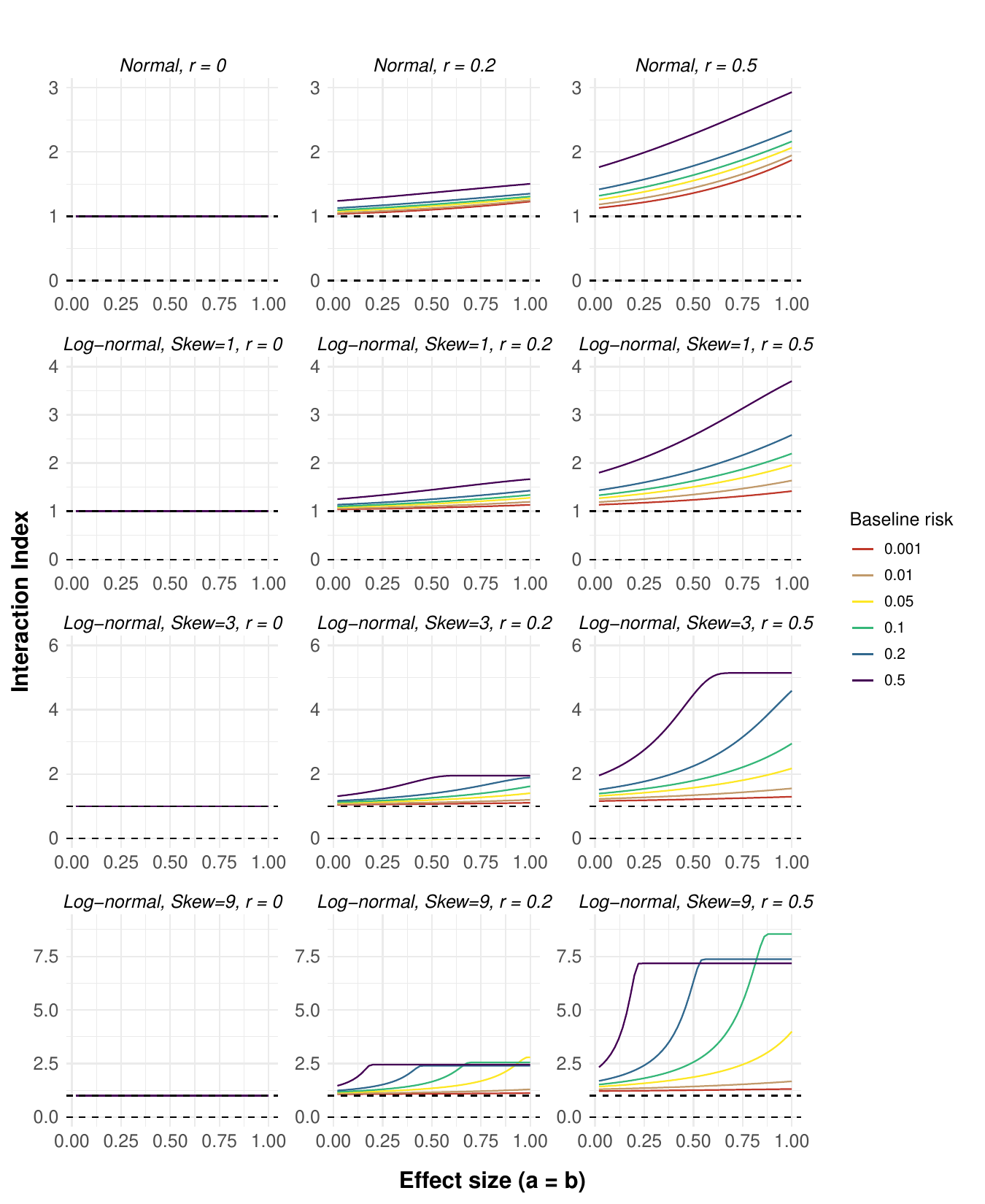}
        };
        % 图 D 标签
        \node[anchor=south west, yshift=0.1em] at (imageD.north west) {\large\textbf{D}};
    \end{tikzpicture}
    
    \caption{Interaction index \(I_I\) for two risk factors affecting different liabilities. The residual liabilities $(C_1, C_2)$ follow either a bivariate standard normal distribution or a standardized bivariate log-normal distribution (skewness = 1, 3, 9) with the correlation \(r\); each residual liability has marginal mean 0 and variance 1.\\
    \textbf{(A, B)} 2D probability density contour plots for residual liability distributions, considering Either-Or scenario (Fig A) and Both-And scenario (Fig B) annotated in the blue area.  \\
    \textbf{(C, D)} \(I_I\) values as the effect size varies from 0 to 1 for each residual distribution for Either-Or scenario (Fig C) and Both-And scenario (Fig D).}
    
    \label{fig:combined_figures}
\end{figure}

\newpage

\begin{figure}[H]
    \centering
    
    % 图 A - 长图
    \begin{tikzpicture}
        % 图片节点
        \node[anchor=south west, inner sep=0] (imageA) at (0,0) {\includegraphics[width=\textwidth]{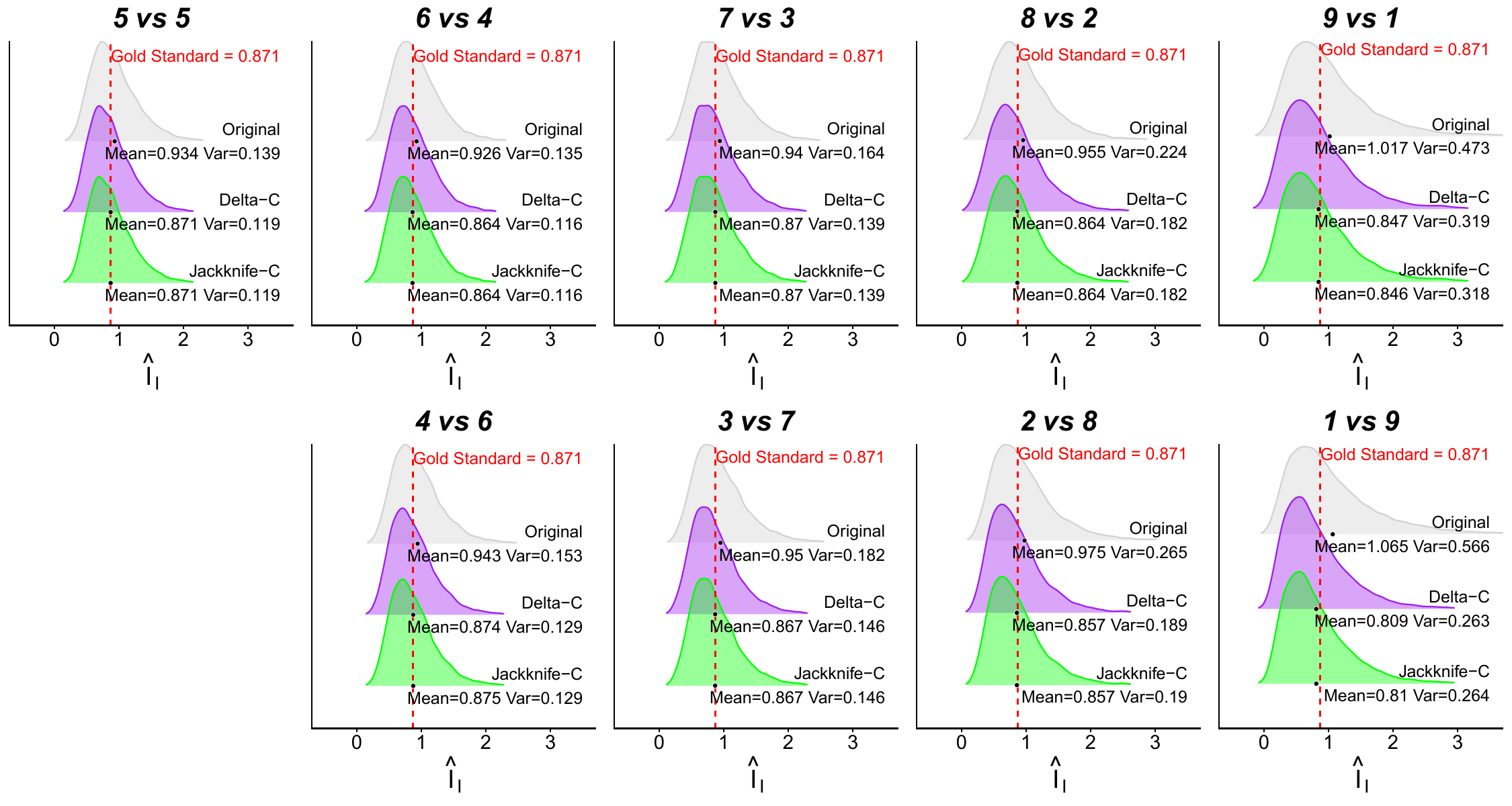}
        };
        % 左上角标签 A（在图片内容之外）
        \node[anchor=south west, yshift=0.1em] at (imageA.north west) {\large\textbf{A}};
    \end{tikzpicture}
    
    \vspace{0.5cm} % 添加垂直间距
    
    % 图 B 和 C 并排
    \begin{tikzpicture}
        % 图 B
        \node[anchor=south west, inner sep=0] (imageB) at (0,0) {\includegraphics[width=0.48\textwidth]{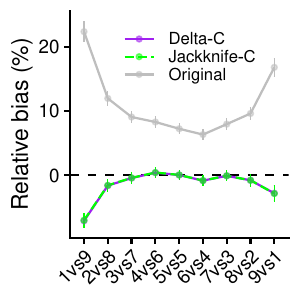}
        };
        % 图 B 标签
        \node[anchor=south west, yshift=0.1em] at (imageB.north west) {\large\textbf{B}};
        
        % 图 C
        \node[anchor=south west, inner sep=0] (imageC) at (0.52\textwidth,0) {\includegraphics[width=0.48\textwidth]{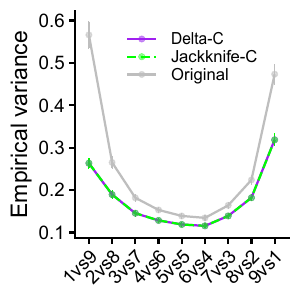}
        };
        % 图 C 标签
        \node[anchor=south west, yshift=0.1em] at (imageC.north west) {\large\textbf{C}};
    \end{tikzpicture}

    \caption{Comparison of different Interaction Index estimators (original, delta‑corrected, and jackknife‑corrected)  under different case–control designs.\\ 
    \textbf{(A)} Ridgeline density plot of each estimator across replicates. The case-control ratio is more and more unbalanced from left to right. To facilitate the comparison among different case-control designs, the range of x-axis is fixed in (-0.5, 3).   \\
    \textbf{(B)} Relative bias for each estimator compared to the gold standard. \\
    \textbf{(C)} Empirical variance of each estimator across replicates. \\
    For all figures, Original: original estimator, denoted as $\widehat{I_I}$;  Delta-C: bias-corrected estimator by second-order delta method, denoted as $\tilde{{I_I}}^{(d)}$; Jackknife-C: bias-corrected estimator by jackknife, denoted as $\tilde{{I_I}}^{(j)}$; Gold standard: the true value of population $I_I$; 'XvsY': case-versus-control ratio. 
    For each case-control ratio, the number of simulation replicates was \(m = 12,000\), and the sample size for each replicate was \(n = 3,000\).
    For figures B and C, error bars show $\pm1.96$ MCSE computed via 20,000 bootstrap resamples of replicates.}
    \label{fig:combined_figures}
\end{figure}

\newpage

\begin{figure}[H]
    \centering
    
    % 图 A - 长图
    \begin{tikzpicture}
        % 图片节点
        \node[anchor=south west, inner sep=0] (imageA) at (0,0) {
            \includegraphics[width=\textwidth]{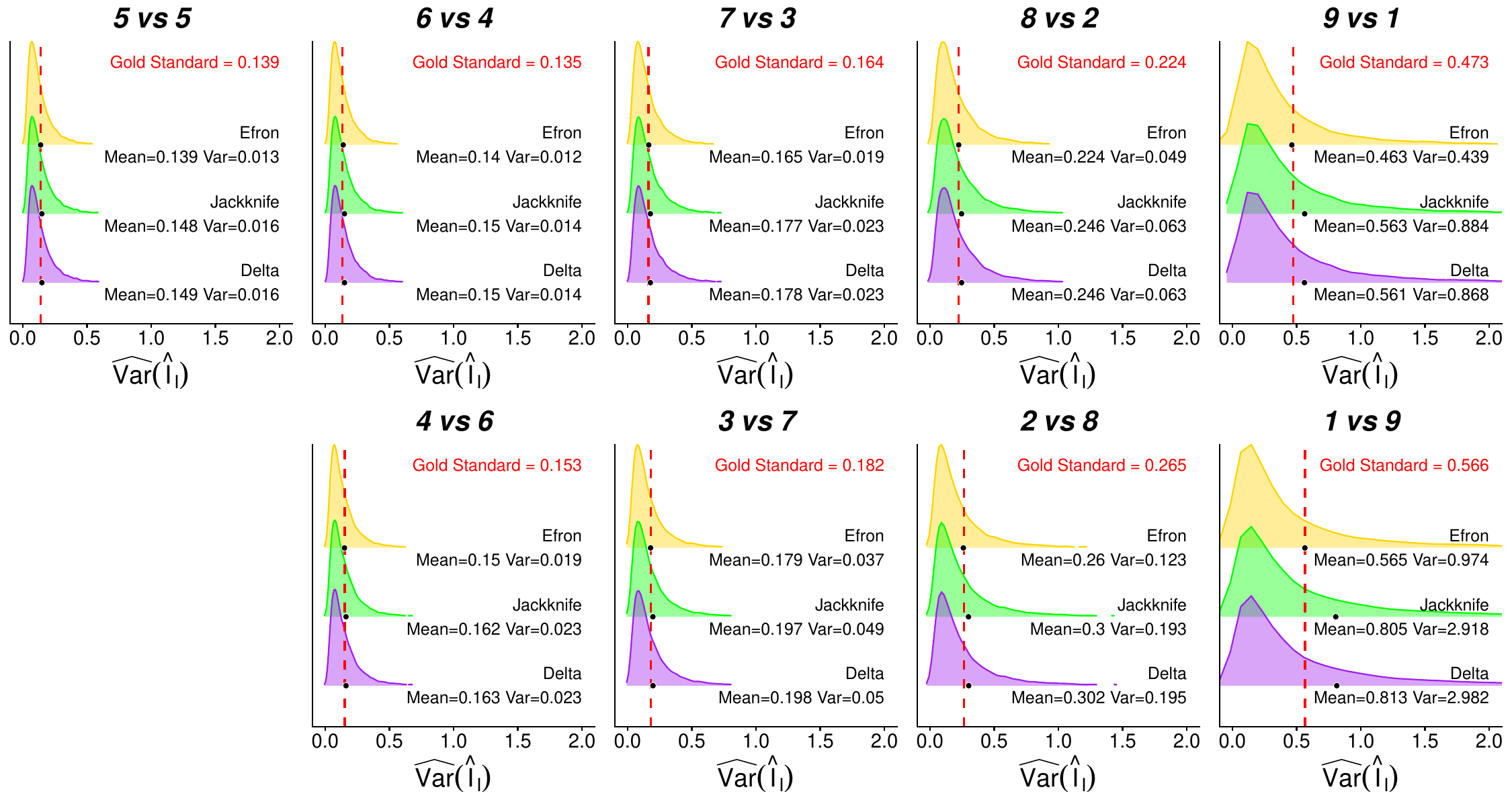}
        };
        % 左上角标签 A（在图片内容之外）
        \node[anchor=south west, yshift=0.1em] at (imageA.north west) {\large\textbf{A}};
    \end{tikzpicture}
    
    \vspace{0.5cm} % 添加垂直间距
    
    % 图 B 和 C 并排
    \begin{tikzpicture}
        % 图 B
        \node[anchor=south west, inner sep=0] (imageB) at (0,0) {
            \includegraphics[width=0.48\textwidth]{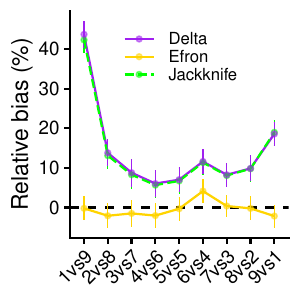}
        };
        % 图 B 标签s
        \node[anchor=south west, yshift=0.1em] at (imageB.north west) {\large\textbf{B}};
        
        % 图 C
        \node[anchor=south west, inner sep=0] (imageC) at (0.52\textwidth,0) {
            \includegraphics[width=0.48\textwidth]{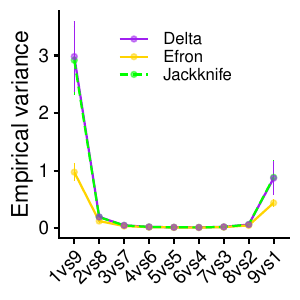}
        };
        % 图 C 标签
        \node[anchor=south west, yshift=0.1em] at (imageC.north west) {\large\textbf{C}};
    \end{tikzpicture}
    
    \caption{Different variance estimators of $\widehat{I_I}$ under different case-control ratios. \\ \textbf{(A)} Ridgeline density plot of each variance estimator across replicates. The case-control ratio is more and more unbalanced from left to right. To facilitate the comparison among different case-control designs, the range of x-axis is fixed in (0, 2). \\
    \textbf{(B)} Relative bias for each variance estimators compared to gold standard. \\
    \textbf{(C)} Empirical variance of each variance estimator across replicates. \\
    For all figures, Delta: first order delta method; Jackknife: jackknife method; Efron: jackknife method with Efron's correction; Gold standard: the empirical variance of $\widehat{I_I}$ across replicates; 'XvsY': case-versus-control ratio. 
    For each case-control ratio, the number of simulation replicates was \(m = 12,000\), and the sample size for each replicate was \(n = 3,000\).
    For figures B and C, error bars show $\pm1.96$ MCSE computed via 20,000 bootstrap resamples of replicates.}
    \label{fig:combined_figures}
\end{figure}

\newpage

\begin{figure}[H]
    \centering
    % 图 A - 长图
    \begin{tikzpicture}
        % 图片节点
        \node[anchor=south west, inner sep=0] (imageA) at (0,0) {\includegraphics[width=\textwidth]{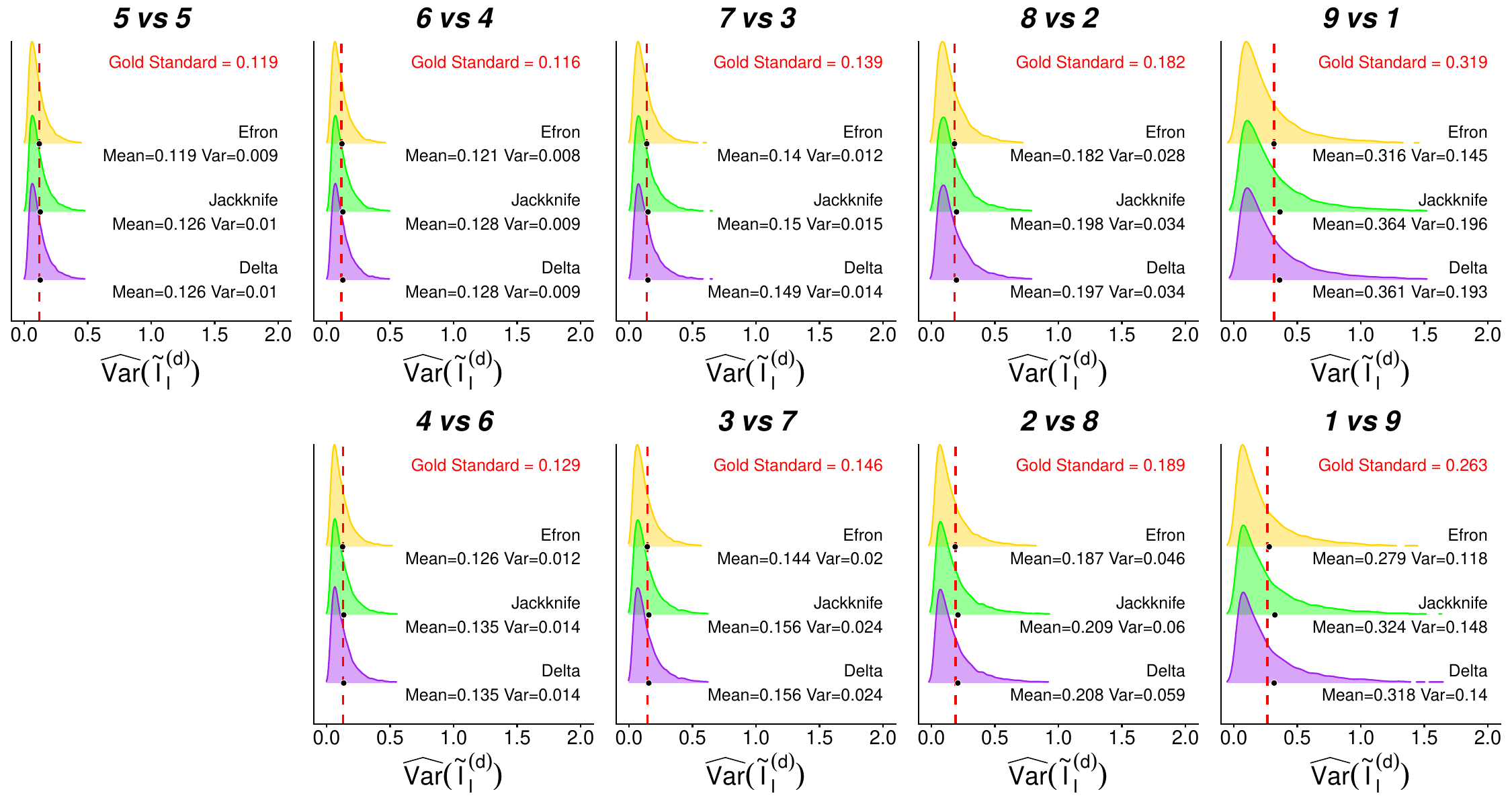}
        };
        % 左上角标签 A（在图片内容之外）
        \node[anchor=south west, yshift=0.1em] at (imageA.north west) {\large\textbf{A}};
    \end{tikzpicture}
    
    \vspace{0.5cm} % 添加垂直间距
    
    % 图 B 和 C 并排
    \begin{tikzpicture}
        % 图 B
        \node[anchor=south west, inner sep=0] (imageB) at (0,0) {
        \includegraphics[width=0.48\textwidth]{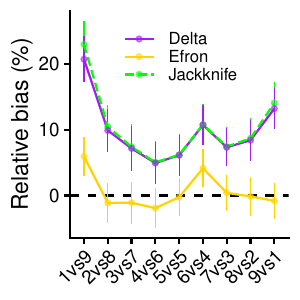}
        };
        % 图 B 标签
        \node[anchor=south west, yshift=0.1em] at (imageB.north west) {\large\textbf{B}};
        
        % 图 C
        \node[anchor=south west, inner sep=0] (imageC) at (0.52\textwidth,0) {
        \includegraphics[width=0.48\textwidth]{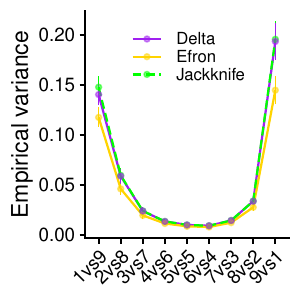}
        };
        % 图 C 标签
        \node[anchor=south west, yshift=0.1em] at (imageC.north west) {\large\textbf{C}};
    \end{tikzpicture}

    \caption{Different variance estimators of $\tilde{I_I}^{(d)}$ under different case-control ratios. \\
    \textbf{(A)} Ridgeline density plot of each variance estimator across replicates. The case-control ratio is more and more unbalanced from left to right. To facilitate the comparison among different case-control designs, the range of x-axis is fixed in (0, 2).  \\
    \textbf{(B)} Relative bias of each variance estimator, compared to gold standard. \\
    \textbf{(C)} Empirical variance of each variance estimator across replicates. \\
    For all figures, Delta: variance estimator by first order delta method; Jackknife: variance estimator by jackknife; Efron: Efron's corrected variance estimator by jackknife; Gold standard: the empirical variance of  $\tilde{I_I}^{(d)}$; 'XvsY': case-versus-control ratio. For each case-control ratio, the number of simulation replicates was \(m = 12,000\), and the sample size for each replicate was \(n = 3,000\). 
    For figures B and C, error bars show $\pm1.96$ MCSE computed via 20,000 bootstrap resamples of replicates. }
\label{fig:combined_figures}

\end{figure}

\newpage

\begin{figure}[H]
    \centering
    % 图 A - 长图
    \begin{tikzpicture}
        % 图片节点
        \node[anchor=south west, inner sep=0] (imageA) at (0,0) {\includegraphics[width=\textwidth]{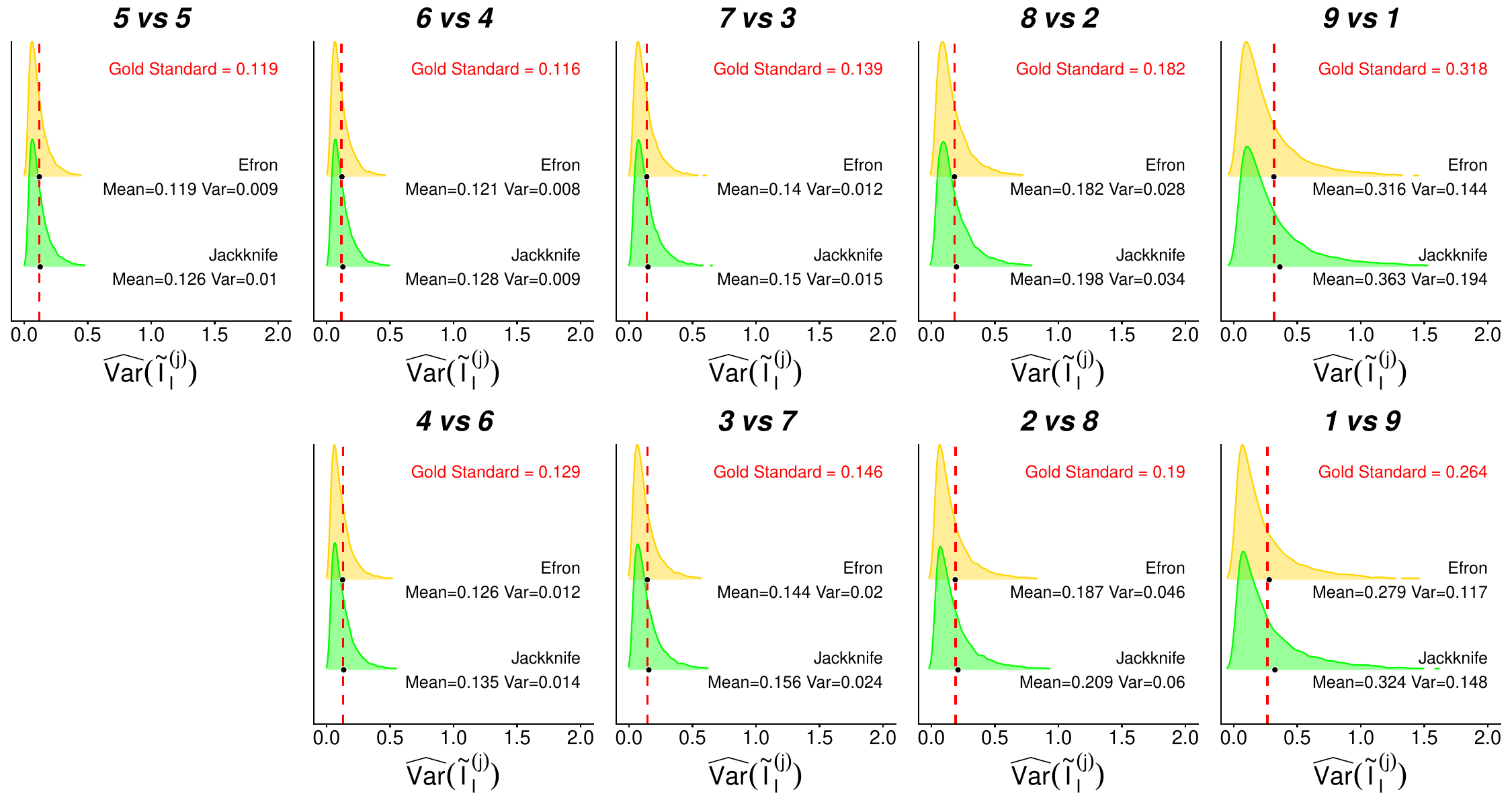}
        };
        % 左上角标签 A（在图片内容之外）
        \node[anchor=south west, yshift=0.1em] at (imageA.north west) {\large\textbf{A}};
    \end{tikzpicture}
    
    \vspace{0.5cm} % 添加垂直间距
    
    % 图 B 和 C 并排
    \begin{tikzpicture}
        % 图 B
        \node[anchor=south west, inner sep=0] (imageB) at (0,0) {
        \includegraphics[width=0.48\textwidth]{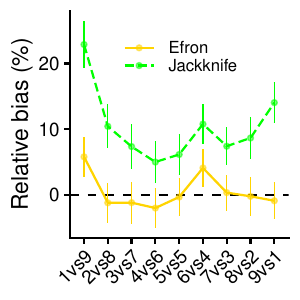}
        };
        % 图 B 标签
        \node[anchor=south west, yshift=0.1em] at (imageB.north west) {\large\textbf{B}};
        
        % 图 C
        \node[anchor=south west, inner sep=0] (imageC) at (0.52\textwidth,0) {
        \includegraphics[width=0.48\textwidth]{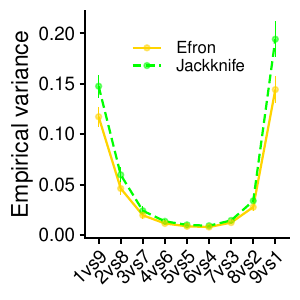}
        };
        % 图 C 标签
        \node[anchor=south west, yshift=0.1em] at (imageC.north west) {\large\textbf{C}};
    \end{tikzpicture}

    \caption{Estimators of variance of $\tilde{I_I}^{(j)}$ under different case control ratios. \\
    \textbf{(A)} Ridgeline density plot of each variance estimator across 3,000 samples. The case control ratio is more and more unbalanced from left to right. To facilitate the comparison among different case-control designs, the range of x-axis is fixed in (0, 2). \\
    \textbf{(B)} Relative bias of each variance estimator, compared to gold standard. \\
    \textbf{(C)} Empirical variance of each variance estimator across replicates. \\
    For all figures, Jackknife: variance estimator by jackknife; Efron: Efron's corrected variance estimator by jackknife; Gold standard: the empirical variance of  $\tilde{I_I}^{(j)}$; 'XvsY': case-versus-control ratio.  For each case-control ratio, the number of simulation replicates was \(m = 12,000\), and the sample size for each replicate was \(n = 3,000\).
    For figures B and C, error bars show $\pm1.96$ MCSE computed via 20,000 bootstrap resamples of replicates.}
\label{fig:combined_figures}

\end{figure}